\documentclass[aps,prd,twocolumn,superscriptaddress,nofootinbib,floatfix]{revtex4-2}
\usepackage{graphicx,amsmath,amssymb,booktabs}
\usepackage[colorlinks=true,linkcolor=blue,citecolor=blue,urlcolor=blue]{hyperref}
\newcommand{\keV}{\,\mathrm{keV}}
\newcommand{\GeV}{\,\mathrm{GeV}}
\newcommand{\TeV}{\,\mathrm{TeV}}
\newcommand{\phd}{\,\mathrm{phd}}
\newcommand{\Erec}{E_{\rm rec}}
\newcommand{\Etrue}{E_R}

\begin{document}
\title{An inconsistency in the efficiency curve of the  LZ230616  nuclear-recoil event\\ and a reinterpretation with an S1--S2 likelihood analysis}
\author{Jayden L.~Newstead}
\email{jnewstead@unimelb.edu.au}
\affiliation{ARC Centre of Excellence for Dark Matter Particle Physics$,$ \\~School of Physics$,$~ The~ University~ of~ Melbourne$,$~ Victoria~ 3010$,$~ Australia}

\author{James B.~Dent} 
\email{jbdent@shsu.edu}
\affiliation{Department of Physics and Astronomy$,$~ Sam ~Houston~ State~ University$,$~ Huntsville$,$~ TX~ 77341$,$~ USA}

\date{\today}

\begin{abstract}
LZ's extended nuclear-recoil (NR) search reported a single candidate event, LZ230616, at $248\keV$, close to the upper edge of its search region, which has prompted numerous dark matter interpretations.
Most of these work in recoil energy, combining the published NR efficiency curve with a Gaussian energy resolution.
We identify an issue with LZ's published efficiency curve: simulating the detector with NEST in LZ's EFT2024 configuration, we find that the efficiency at the upper edge of the search region falls $2.6$ times more slowly than published, while the midpoint of the efficiency roll-off agrees with the published value. 
We reinterpret the event directly in the detector's S1 and S2 signals, and find that the most likely recoil energy given both signals is $230\keV$ ($68\%$ range $216$--$258\keV$), compared with $248\keV$ from the total quanta.
As an example of the effect on dark matter interpretations, for endothermic inelastic dark matter with a mass of $1\TeV$, the corrected efficiency and the S1--S2 treatment together lower the best-fit mass splitting by $15\keV$ and extend the $95\%$ CL region down from $\delta\simeq220\keV$ to $\delta\simeq190\keV$.
We give a simple recipe for such fits and provide our simulated efficiency and event likelihood functions.
\end{abstract}
\maketitle

\section{Introduction}

LZ's extended nuclear-recoil (NR) search~\cite{LZ:2026axp} found one event, LZ230616, with a reconstructed energy of $248\pm23\,({\rm stat})\keV_{\rm nr}$, in a region with negligible expected background.
It has been interpreted as endothermic inelastic dark matter, notably a $\sim\!1\TeV$ Higgsino with $\delta\simeq350\keV$~\cite{Su:2026rwz,Freese:2026sga,Wu:2026nhi,DiMauro:2026ldr,Du:2026guj,Unwin:2026rdp}, and as exothermic inelastic dark matter~\cite{deLima:2026shq,Dent:2026bji}.


Interpretation of this result requires two ingredients: the expected number of events in the search region, and the probability of observing the event at the given energy.
The simplest NR analyses take the NR efficiency as a function of true recoil energy, $\epsilon(\Etrue)$ (Fig.~S2 of Ref.~\cite{LZ:2026axp}), and a Gaussian resolution, $\sigma_E/E\simeq9.3\%$.

Alternatively, an analysis can be performed directly in S1 and S2, just as LZ's own analysis is performed. This is facilitated by the open-source NEST package and detector configurations provided by the LZ collaboration. While this requires additional computation, it allows for a more accurate interpretation of the experimental data.

Furthermore, in this case the two approaches diverge even further because LZ230616 sits toward the upper edge of the region of interest (ROI), $\mathrm{S1c}<600\phd$. This upper edge cuts through the 68\% contour of the expected signal region for a $248\keV$ event. Finally, models favored by the lone high-energy event, such as endothermic dark matter (DM), have NR spectra that peak above the ROI, which makes a full S1--S2 likelihood treatment of the event's energy even more important.

This note compares the two approaches and demonstrates the effect a full S1--S2 analysis has on fits with an endothermic spectrum.
We use only the LZ high-energy ROI from the EFT analysis ($3<\mathrm{S1c}<600\phd$, $10^{2.75}<\mathrm{S2c}<10^{4.15}\phd$, raw $\mathrm{S2}\ge645\phd$).

\section{Detector model and NR Efficiency}
We simulate NRs with NEST~\cite{NEST:v2.4.5beta,Szydagis:2021hfh}\footnote{nestpy~2.1.3, which bundles NEST at commit \texttt{541b643}, 23 commits after the tag v2.4.5beta.}, with the \texttt{LZ\_WS2024} detector in the \emph{EFT2024 configuration}: $g_1=0.1104$, $g_2=34.5\phd/e^-$, a drift field of $96.5$~V/cm, and the EFT2024 NR mean yields and fluctuation (width) parameters. The EFT configuration includes an updated fluctuation model which grows with energy (where before it was constant). This model better reproduces the detector's response at higher NR energies, such as those of the EFT analysis. To calibrate the NR response, LZ measures recoils of D-D neutrons ($0$--$74\keV$) and AmBe neutrons ($0$--$330\keV$)~\cite{LZ:2026axp}. Above $\simeq330\keV$ the simulated response is an extrapolation. 

\begin{figure*}[t]
\includegraphics[width=\textwidth]{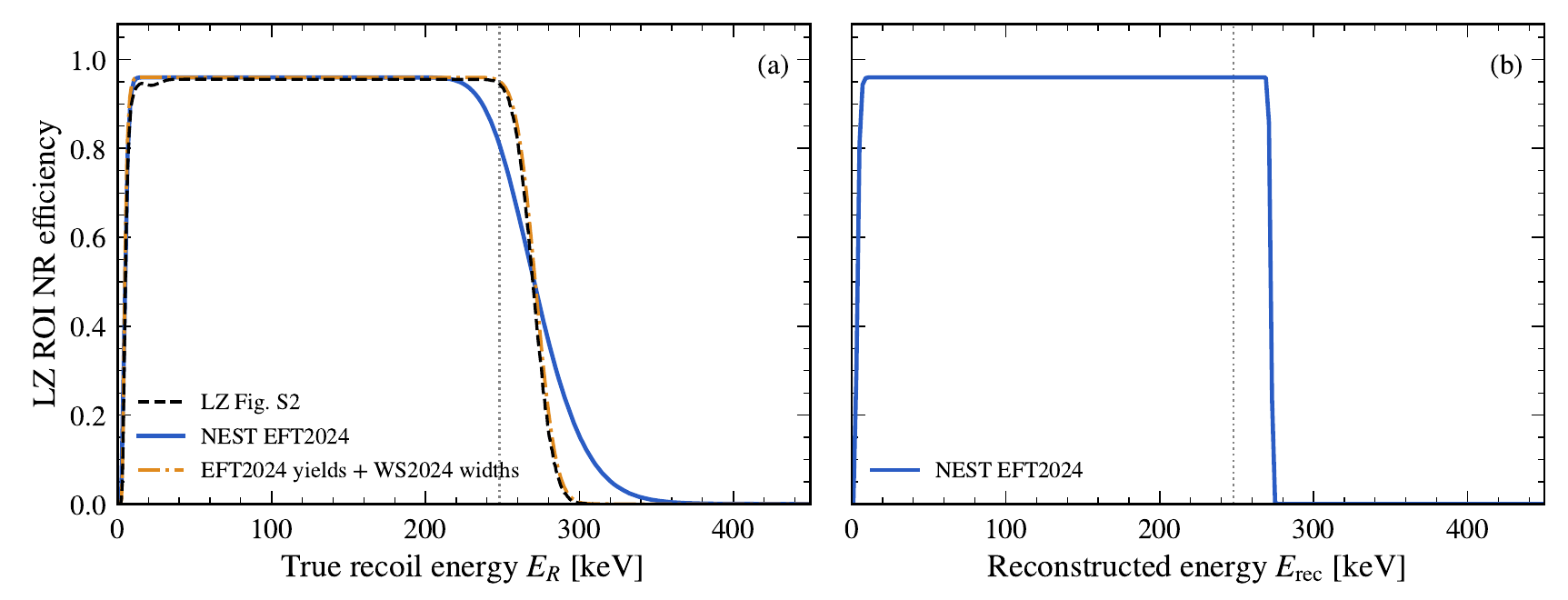}
\caption{LZ ROI efficiency for NRs as a function of (a) true recoil energy and (b) reconstructed energy.
Blue: NEST with LZ's EFT2024 model. Dashed (a): LZ's published curve (Fig.~S2 of Ref.~\cite{LZ:2026axp}). Dash-dotted: the EFT2024 mean yields combined with the WS2024 (constant) fluctuation parameters.
The reconstructed energy maps the combined energy $W(\mathrm{S1c}/g_1+\mathrm{S2c}/g_2)$ onto the median true energy.
The dotted line marks $248\keV$.}
\label{fig:eff}
\end{figure*}

We perform a Monte Carlo, spreading events uniformly throughout the fiducial region, $r<660$~mm, with $2\times10^4$ events per 2 keV step from 2 keV to 100 keV, $10^6$ events per $2\keV$ from $100$ to $520\keV$, and $10^7$ events with a flat spectrum up to $1050\keV$. From this sample we find the NR band and NR efficiency curve (which we scale to match the 96\% efficiency plateau).

Figure~\ref{fig:eff}(a) shows the ROI efficiency versus true recoil energy. LZ's published curve has its 50\% point within $2\keV$ of ours but a much sharper edge, which we were unable to reproduce with the EFT2024 model. We note that LZ's curve can be reproduced using the EFT2024 mean yields combined with the older WS2024 fluctuation parameters (dash-dotted in Fig.~\ref{fig:eff}(a)), which give much smaller quanta fluctuations at these energies.\footnote{This issue has been confirmed in private communication with members of the collaboration.} Using this sharper curve for the efficiency $\epsilon(\Etrue)$ in a reinterpretation erroneously weights the contribution of recoils in the roll-off region $\sim\!220$--$360\keV$, affecting fits of spectra to LZ230616.

As a function of reconstructed energy, $\Erec$ [Fig.~\ref{fig:eff}(b)], the efficiency is nearly a step at $272\keV$. This is because, at these energies, 95\% of the visible energy goes into S1, and so the ROI cut on S1c is almost a direct cut on $\Erec$. The slow fall in the efficiency in true energy $\Etrue$ is due to the energy resolution. Since the energy resolution is approximately Gaussian about the true recoil energy, with width $\sigma_E$, the roll-off should fall from 84\% to 16\% over $\approx 2\sigma_E$. This is what we observe from our NEST simulation, providing a further sanity check of our result.

These results are summarized in Table~\ref{tab:models}. The final column was obtained by repeating the simulation with WS2024 widths with all other settings kept the same as the EFT2024 simulation.

\section{The event in S1--S2}
\begin{figure*}[t]
\includegraphics[width=\textwidth]{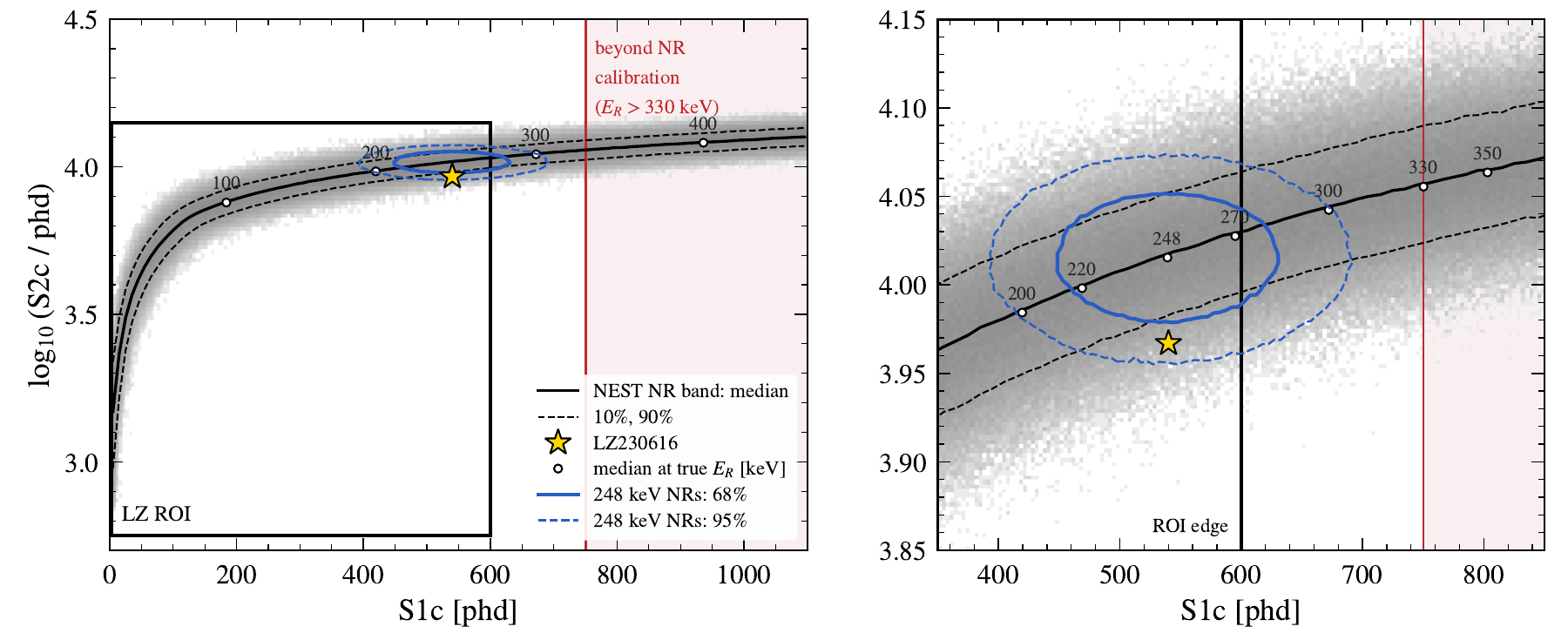}
\caption{NEST EFT2024 NR band in (S1c, $\log_{10}$S2c), from a flat recoil spectrum (gray), with its median and $10$--$90\%$ range (black).
Circles mark the median response at the indicated true energies.
Blue contours enclose $68\%$ and $95\%$ of $248\keV$ recoils ($10^6$ events).
The solid black lines indicate the LZ ROI, and the red shaded region lies beyond NEST's NR calibration (the median S1c of $330\keV$ recoils, the AmBe endpoint).
The star is LZ230616. The right panel zooms in on the event.}
\label{fig:s1s2}
\end{figure*}

Figure~\ref{fig:s1s2} shows the NEST NR band with the ROI and the event LZ230616 at $(\mathrm{S1c},\mathrm{S2c})=(540.1,\,9268)\phd$.
The contours enclose $68\%$ (solid) and $95\%$ (dashed) of $248\keV$ recoils.
The slower efficiency fall leads to the contours not being wholly contained within the ROI edge at $600\phd$. We also see that the event lies $1.8\sigma$ below the NR band in S2 at its S1 (LZ quotes $1.5\sigma$~\cite{LZ:2026axp}). This difference may be attributed to our analysis neglecting the event's position within the detector. We have done this for simplicity and because we don't have the full position-dependent maps of $g_1$ and $g_2$.

In the EFT2024 model the S1 and S2 fluctuations of NRs at fixed energy are nearly independent (their correlation is $\lesssim0.03$), unlike the recombination-dominated anticorrelation familiar from electron recoils.
Therefore, while S2 contributes only 5\% of the visible energy, it essentially provides an independent measure of the energy. This demonstrates the added utility of the S1--S2 approach since a one-dimensional Gaussian in $\Erec$ cannot capture this.

The quoted energy of the event is reproduced by the combined-energy estimate, which converts the total number of quanta into a recoil energy through the mean yield,
\begin{equation}
\frac{\mathrm{S1c}}{g_1}+\frac{\mathrm{S2c}}{g_2}=\alpha\,\Etrue^{\beta},
\end{equation}
with $\alpha=11.21$ and $\beta=1.113$ in the EFT2024 configuration. It gives $247\keV$, consistent with the reported $248\keV$ value.
The most likely recoil energy given S1 and S2 separately, i.e.\ the energy at which the simulated density at the event's position is largest, is about $230\keV$, with a $68\%$ interval of $216$--$258\keV$. We note that the two values are not inconsistent, since they are different estimators of the energy. However, since we are often interested in finding a model or model parameters that provide the largest probability of producing a given signal, the latter estimate is more valuable.

\begin{table*}[t]
\caption{Published LZ numbers against our NEST simulation with the EFT2024 configuration and with the old WS2024 fluctuation parameters. 
(a)~Quoted statistical uncertainty, taken to be the energy spread at fixed signal.
(b)~From the dashed lines of Fig.~2 of Ref.~\cite{LZ:2026axp}.}
\label{tab:models}
\begin{ruledtabular}
\begin{tabular}{lccc}
 & LZ published & EFT2024 & EFT2024 yields, WS2024 widths \\
\hline
Efficiency, 50\% of plateau [keV]                 & 270.4 & $271.97\pm0.03$ & $271.83\pm0.03$ \\
Efficiency roll-off, 84\%--16\% [keV]             & 19.9  & $51.6\pm0.1$  & $20.37\pm0.02$  \\
Energy half-width at the candidate's S1c [keV]  & 23\textsuperscript{a} & $24.3\pm0.1$ & $9.95\pm0.05$ \\
Normalized NR band width at $540\phd$ & 1\textsuperscript{b} & $1.004\pm0.003$ & $1.150\pm0.004$ \\
\end{tabular}
\end{ruledtabular}
\end{table*}

\begin{figure}[t]
\includegraphics[width=\columnwidth]{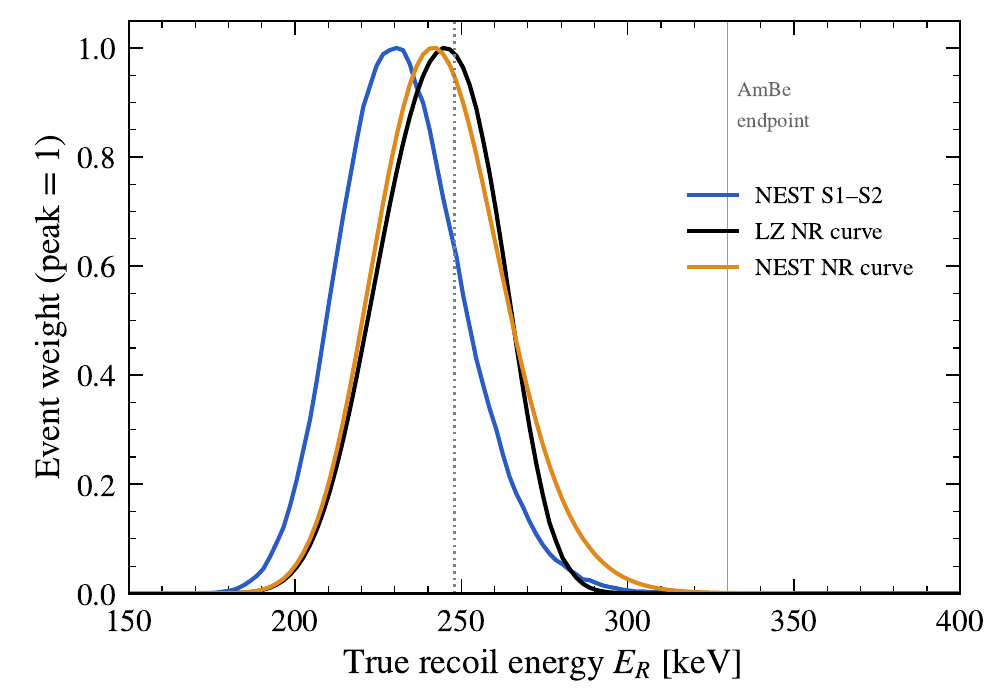}
\caption{Weight given to a recoil of true energy $\Etrue$ by the event term $B$ (each normalized to its peak).
NEST S1--S2: NEST's density at the measured S1 and S2. LZ and NEST NR curve: a Gaussian centered at $\Etrue$ with width $0.093\Etrue$, evaluated at $248\keV$, times the LZ or NEST NR efficiency.}
\label{fig:kernel}
\end{figure}

\begin{figure*}[!t]
\includegraphics[width=\textwidth]{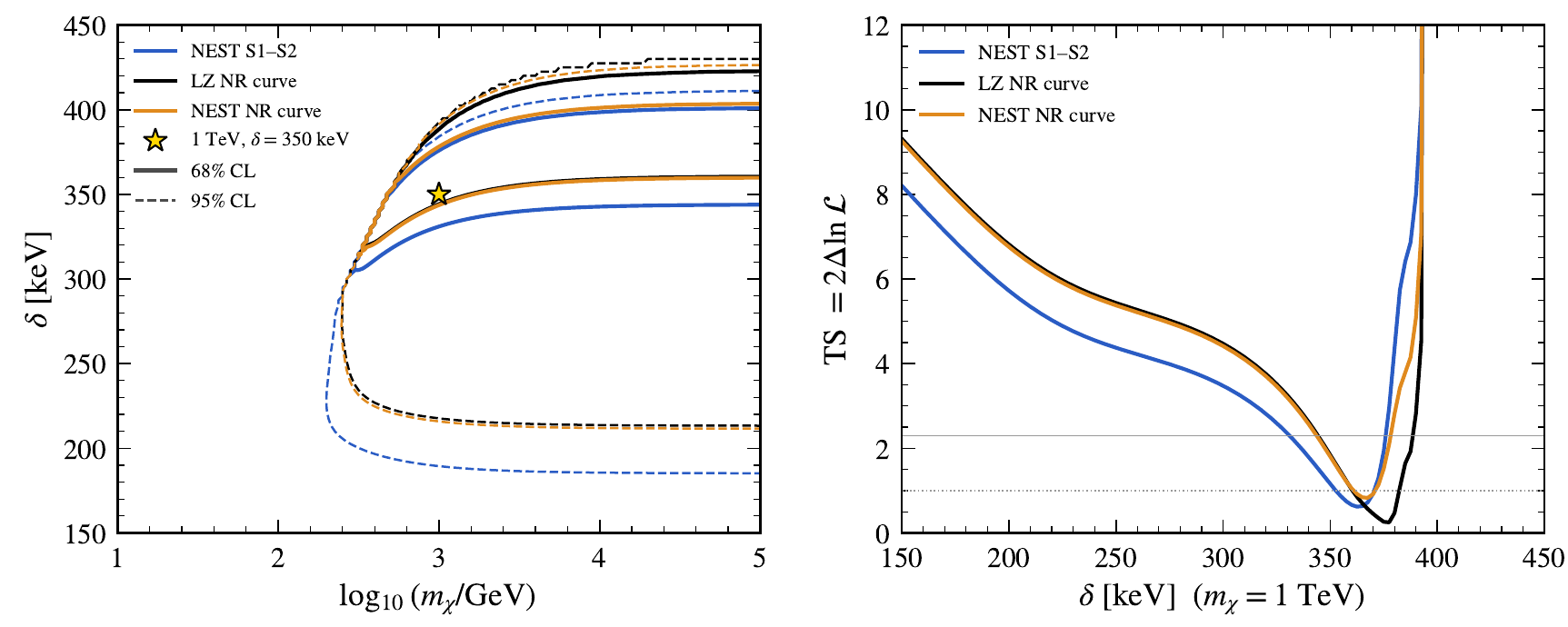}
\caption{Endothermic inelastic dark matter fits to LZ230616 in the LZ ROI.
Left: $68\%$ (solid) and $95\%$ (dashed) CL regions in $(m_\chi,\delta)$ for the NEST S1--S2 analysis, LZ's NR efficiency with Gaussian smearing (LZ NR curve), and NEST's NR efficiency with Gaussian smearing (NEST NR curve). The star is the benchmark of Ref.~\cite{Freese:2026sga}.
Right: test statistic versus $\delta$ at $m_\chi=1\TeV$, relative to the global best fit of each analysis.}
\label{fig:fits}
\end{figure*}

\begin{table}[b]
\caption{Endothermic fits at $m_\chi=1\TeV$: best-fit splitting, $68\%$ and $95\%$ CL ranges in keV (2D, as in Fig.~\ref{fig:fits}), and the test statistic of the benchmark $\delta=350\keV$.}
\label{tab:fits}
\begin{ruledtabular}
\begin{tabular}{lcccc}
analysis & $\hat\delta$ & $68\%$ & $95\%$ & TS(350) \\
\hline
NEST S1--S2 & 363 & 333--375 & 190--383 & 1.2 \\
LZ NR curve & 378 & 345--388 & 220--393 & 1.8 \\
NEST NR curve & 368 & 345--378 & 218--390 & 1.8 \\
\end{tabular}
\end{ruledtabular}
\end{table}

\section{Likelihood fit with endothermic DM}
With our data interpretation established, we now describe its effects on the endothermic inelastic dark matter interpretation of the event, which is prevalent in the literature. To do this, we perform a simple likelihood fit based on two model parameters, $(m_\chi,\delta)$, the dark matter mass and its mass splitting, respectively. 

With a single event, assuming zero background and profiling over the cross section, the extended likelihood is $\ln\mathcal{L} = \ln B - \ln A$, with:
\begin{equation}
A=\int\! d\Etrue\,\epsilon(\Etrue)\,\frac{dR}{d\Etrue},\quad B=\int\! d\Etrue\,p_{\rm ev}(\Etrue)\,\frac{dR}{d\Etrue},
\end{equation}
where $A$ sets the expected number of events in the ROI, and $B$ is the event term. $p_{\rm ev}(\Etrue)$ is the probability density for a recoil of energy $\Etrue$ to be observed at the position of LZ230616 (in either $\Erec$ or S1--S2, depending on the analysis). The recoil rate uses spin-independent scattering summed over xenon isotopes, the Helm form factor, and the Standard Halo Model with the conventions of Ref.~\cite{Baxter:2021pqo}.

We compare three analyses of the same event:
\begin{itemize}
\item[(i)] \textbf{NEST S1--S2.} With NEST's efficiency, $\epsilon(\Etrue)$, and probability density for the measured S1 and S2 (estimated from the raw MC with a small Gaussian kernel),
$ p(\mathrm{S1c}_{\rm ev},\log_{10}\mathrm{S2c}_{\rm ev}\,|\,\Etrue)\,$.
\item[(ii)] \textbf{LZ NR curve.} Taking $\epsilon$ from LZ's Fig.~S2, and a Gaussian probability density, $G(x\,|\,\mu,\sigma_E)$, the event term is $p_{\rm ev}(\Etrue) =\epsilon(\Etrue)\,G(248\keV\,|\,\Etrue,\,0.093\,\Etrue)$.
\item[(iii)] \textbf{NEST NR curve.} As (ii), but with NEST's $\epsilon(\Etrue)$ from Fig.~\ref{fig:eff}(a).
\end{itemize}

The second analysis reproduces the method from some fits in the literature, e.g., Refs.~\cite{McCabe:2026crm,Wu:2026nhi}, while the third shows the result after correcting for the erroneous efficiency curve.

Figure~\ref{fig:kernel} shows the event weight $p_{\rm ev}(\Etrue)$ each analysis assigns to a recoil of true energy $\Etrue$.
Analyses (ii) and (iii) center it near $245\keV$, with a width of about $23\keV$; however, the sharper efficiency causes the LZ curve to fall faster, with negligible weight above $290\keV$. The S1--S2 density peaks at $230\keV$, because of the low S2, and assigns less weight than the NEST NR analysis above $240\keV$.

Figure~\ref{fig:fits} shows the fits in the $(m_\chi,\delta)$ plane for endothermic scattering ($\delta>0$), with $68\%$ and $95\%$ CL regions ($2\Delta\ln\mathcal{L}=2.30$, $6.18$).
Table~\ref{tab:fits} lists the results at a benchmark value of $m_\chi=1\TeV$.
All three analyses leave the mass unconstrained from above. From below they require $m_\chi>316\GeV$ (i) and $355\GeV$ (ii, iii) at $68\%$ CL, after profiling over $\delta$. 

Compared with the NR analyses, the lower favored energy for the event in the S1--S2 analysis moves the preferred splitting down by $\sim\!15\keV$ and extends the $95\%$ region to lower $\delta$.
This is partly explained by the erroneous efficiency curve, but after correcting it, analysis (iii) still finds a larger best-fit $\delta = 368\keV$.

\section{Discussion}

In this note we have explored the effect of performing a reinterpretation of the LZ event LZ230616 using a full simulation in the S1 and S2 channels, rather than with quoted NR parameters. In doing so we identified an error in LZ's published NR efficiency curve, which is used in a large number of reinterpretations of the signal. Beyond this issue, we find that, using a likelihood approach in S1--S2, the most likely recoil energy given both signals is $230\keV$ ($68\%$ interval $216$--$258\keV$), while the combined-energy estimate remains consistent with LZ's value of $248\keV$.

The effect of the present analysis on the endothermic inelastic dark matter interpretation at a benchmark DM mass value of $1\TeV$ is to lower the best-fit splitting from $378\keV$ to $363\keV$ and extend the $95\%$ CL region down to $\delta\simeq190\keV$ instead of $220\keV$ (Table~\ref{tab:fits}).

We find that, in order to accurately fit a dark matter model to LZ230616, one can follow the recipe:
\begin{enumerate}
\item Take the expected number of events from the efficiency in \emph{true} recoil energy, simulated with the S1--S2 selection.
\item Enter the event through its measured S1 and S2, not through a Gaussian at $248\keV$.
\end{enumerate}

These points are not specific to endothermic scattering. Any model fit can be repeated in the same way. To facilitate further analyses, we provide a file, \texttt{lz\_roi\_nest\_EFT2024.csv}, which gives $\epsilon(\Etrue)$ and the event density $p(\mathrm{S1c}_{\rm ev},\log_{10}\mathrm{S2c}_{\rm ev}\,|\,\Etrue)$ on a $2\keV$ grid. 

Our analysis used the search ROI only, and a single event, with the aim of demonstrating the size of the effect going from an NR analysis to one in S1--S2. An extension of this procedure for multi-event scenarios is straightforward.

\section{Acknowledgments}

The authors acknowledge discussions with Matthew Szydagis and Sky Shi for help in clarifying LZ's NEST approach. We also acknowledge discussions with Bhaskar Dutta, Kevin Kelly, Rupak Mahapatra, Joel Meyers, Subir Sabharwal, Louis Strigari, and Flip Tanedo. JBD acknowledges support from the National Science Foundation under grant no. PHY2412995. JLN is
supported by the Australian Research Council through
the ARC Centre of Excellence for Dark Matter Particle
Physics, CE200100008.

\bibliography{refs}
\end{document}